\pdfoutput=1
\documentclass[10pt,journal]{IEEEtran}

\usepackage{amsmath,amssymb,amsthm}
\usepackage{graphicx}
\usepackage{booktabs}
\usepackage{multirow}
\usepackage{xcolor}
\usepackage{hyperref}
\usepackage{microtype}
\usepackage{enumitem}
\usepackage{placeins}

\hypersetup{
  colorlinks=true,
  linkcolor=blue!60!black,
  citecolor=blue!60!black,
  urlcolor=blue!60!black
}

\newtheorem{lemma}{Lemma}
\newtheorem{proposition}{Proposition}

\begin{document}

\title{A False Sense of Security: How FLAME Collapses into a Biased Update-Norm Filter}

\author{Chuyang~Sun, Zhicheng~Xu, Sirui~Chen, and~Hongbing~Cheng%
\thanks{C.~Sun, Z.~Xu, S.~Chen, and H.~Cheng are with the College of Computer Science and Technology, Zhejiang University of Technology, Hangzhou 310023, China (e-mail: 221125120307@zjut.edu.cn; 1111912015@zjut.edu.cn; 913314071@qq.com; chenghb@zjut.edu.cn). \textit{(Corresponding author: Hongbing Cheng.)}}%
}

\markboth{Preprint --- Under Review}{Sun \MakeLowercase{\textit{et al.}}: A False Sense of Security in FLAME}

\maketitle

\begin{abstract}
FLAME aims to filter malicious directions in federated learning, yet our geometric and empirical audit shows it structurally collapses into a norm filter. This hidden bias creates an illusion of security, excluding large-norm honest clients while admitting subtle backdoors across diverse settings. We further distill a concise audit protocol.
\end{abstract}


\section{Introduction}
\label{sec:intro}

\IEEEPARstart{F}{ederated} learning (FL) trains a shared global model across distributed clients without centralizing raw private data~\cite{mcmahan2017fedavg}. Because the server cannot inspect local training sets, FL is vulnerable to \emph{backdoor attacks} that implant trigger-activated misclassifications while preserving clean accuracy~\cite{gu2019badnets,bagdasaryan2020backdoor,xie2020dba}. Among server-side robust aggregators~\cite{shejwalkar2021ndss}, \textbf{FLAME}~\cite{nguyen2022flame} (USENIX Security~'22; over $620$ Scopus citations as of December 2026) remains a canonical defense and standard baseline in security evaluations through 2026~\cite{li2024backdoorindicator,fereidooni2024freqfed,yang2025filterfl,zhu2026gbhinder}. Its core design separates directional and magnitude filtering across three sequential stages: (1)~dynamic clustering of uploaded model weights via pairwise cosine distance with HDBSCAN~\cite{campello2013hdbscan} to reject angular anomalies, (2)~adaptive clipping of admitted updates to the round median norm, and (3)~calibrated Gaussian noising. Yet this seemingly decoupled pipeline harbors a structural geometric flaw that has sustained a long-standing illusion of security.

FLAME is widely regarded as a strong backdoor defense, backed by favorable independent evaluations~\cite{huang2023multimetrics} and practical deployment recommendations~\cite{ye2025breaking}, with its decoupled angular filtering and norm control intended to resist diverse attacks~\cite{nguyen2022flame}. \textbf{In this paper, we show that this premise breaks down structurally:} rather than isolating malicious directions, FLAME's absolute-weight cosine clustering collapses into an \emph{update-norm truncation filter} that retains small-norm updates and discards large-norm ones. This hidden bias carries two severe consequences for trustworthy FL. First, it creates an \emph{illusion of security} in standard benchmarks: high detection rates often reflect settings where attackers happen to produce larger updates than honest peers---such as training more local epochs~\cite{nguyen2022flame,ye2025breaking}, scaling updates~\cite{bagdasaryan2020backdoor}, or targeting converged checkpoints~\cite{nguyen2023flamev5}. By contrast, simple low-budget or small-norm attackers slip through undetected~\cite{li20233dfed,li2024backdoorindicator}. Second, even in the complete absence of attackers, FLAME systematically penalizes data-rich or high-budget honest clients whose naturally larger updates sit outside the inner norm shell, degrading both clean accuracy and client participation fairness. Prior studies have documented pieces of this behavior---low-norm evasion~\cite{li20233dfed,li2024backdoorindicator}, epoch and data-skew sensitivity~\cite{ye2025breaking}, and pretraining-dependent outcomes~\cite{nguyen2023flamev5}---but explain them only locally. None identifies the single geometric root cause unifying them all: FLAME's absolute-weight cosine metric collapses into update-norm ranking.

We close this gap through geometric analysis and controlled empirical auditing, addressing three research questions:
\begin{itemize}[leftmargin=*,itemsep=0pt,topsep=2pt]
\item \emph{RQ1:} What geometric quantity does FLAME's absolute-weight cosine clustering actually measure, and how does it interact with Stage~2 clipping?
\item \emph{RQ2:} How does this measured quantity govern client admission in practice, driving both backdoor evasion and honest-client exclusion?
\item \emph{RQ3:} How should FL defenses be audited against hidden norm bias, and can simply clustering relative updates instead of absolute weights eliminate this failure?
\end{itemize}

To answer RQ1--RQ3 directly, we combine second-order geometric analysis with controlled causal audits and make three contributions:
\begin{enumerate}[leftmargin=*,itemsep=1pt,topsep=2pt]
    \item \textbf{Proving that FLAME's clustering collapses into norm filtering and neutralizes Stage~2 clipping (RQ1; Section~\ref{sec:theory}):} We prove a second-order tangent-space collapse lemma (Lemma~\ref{lem:collapse}) and an exact norm-order selection proposition under FLAME's HDBSCAN configuration (Proposition~\ref{prop:shell}), showing that Stage~1's norm filtering structurally leaves at least $m{-}1$ of the $m$ admitted updates unclipped by Stage~2.
    \item \textbf{Causally confirming how update norm drives evasion, hysteresis, and honest exclusion (RQ2; Sections~\ref{sec:core}--\ref{sec:gen}):} Across early and converged checkpoints, natural data-volume heterogeneity, and four mainstream implementations, we show that malicious rejection flips cleanly with relative norm, uncover controllable entry-window hysteresis ($>92\%$ attack success rate, ASR), and causally isolate update norm via fixed-trajectory sweeps, zero-attacker controls, and equal-norm replay (cutting the honest exclusion gap by $87\%$).
    \item \textbf{Distilling a four-point audit protocol and testing the relative-update fix (RQ3; Sections~\ref{sec:core}--\ref{sec:modern}):} We distill a four-point audit protocol and demonstrate its diagnostic utility on three 2023--2025 defenses, while showing that clustering relative updates removes norm bias yet still leaves over $80\%$ ASR across early and heterogeneous regimes (recovering selectivity only on converged IID checkpoints).
\end{enumerate}

\section{Background and Audit Protocol}
\label{sec:setup}

\subsection{FLAME Pipeline and Audited Implementations}
In round $t$, a central server broadcasts global weights $w \in \mathbb{R}^d$ to $n$ sampled clients ($n{=}10$ by default, $n{=}20$ in Section~\ref{sec:gen}) drawn uniformly without replacement from $N{=}100$ participants. Each client $i$ runs local SGD and returns $w_i = w + \Delta_i$ with update norm $r_i = \|\Delta_i\|_2$. Following FLAME Algorithm~1~\cite{nguyen2022flame}, the server executes three sequential stages:
\begin{enumerate}[leftmargin=*,itemsep=1pt,topsep=2pt]
    \item \emph{Dynamic Clustering:} Compute pairwise cosine distances $d_{\cos}(w_i, w_j) = 1 - \frac{\langle w_i, w_j\rangle}{\|w_i\|_2\|w_j\|_2}$ over uploaded full-model weights and cluster via HDBSCAN~\cite{campello2013hdbscan} with \texttt{min\_cluster\_size}$=m=\lfloor n/2\rfloor{+}1$, \texttt{allow\_single\_cluster=True}, and \texttt{min\_samples}$=1$, matching FLAME's original configuration~\cite[Appendix~E]{nguyen2022flame} and community reproductions such as \texttt{FLPoison}~\cite{flpoison2024}.
    \item \emph{Adaptive Norm Clipping:} Compute the round median update norm $S = \mathrm{median}_j(r_j)$ and clip each admitted update $\Delta_i$ to $\min(1, S/r_i)\,\Delta_i$.
    \item \emph{Calibrated Noising:} Average the clipped admitted updates and add isotropic Gaussian noise $\mathcal{N}(0, (\sigma_n S)^2 I)$. Throughout the paper, every experiment uses the original paper scale $\sigma_n{=}0.001$ (Appendix~B.3 of~\cite{nguyen2022flame}), except the dedicated \texttt{FLPoison} codebase row in Table~\ref{tab:cross} which retains its native per-layer scale ($1.2{\times}10^{-5} S\,\mathrm{std}(w_\ell)$).
\end{enumerate}
Section~\ref{sec:gen} also confirms that HDBSCAN's default \texttt{min\_samples}$=m$ yields the same qualitative trends.

Because community reproductions differ in which parameters they cluster and how they invoke HDBSCAN, a natural question is whether norm bias is merely an artifact of one implementation. To rule this out, Section~\ref{sec:gen} audits four mainstream implementations side by side in a unified PyTorch harness: (i)~our faithful \textbf{Paper Algorithm~1} reproduction using precomputed cosine distances on trainable parameters; (ii)~\textbf{\texttt{FLPoison}}~\cite{flpoison2024} (native cosine HDBSCAN with per-layer noising); (iii)~\textbf{\texttt{3DFed}}~\cite{li20233dfed} (clustering restricted to final FC weights); and (iv)~\textbf{\texttt{zhmzm/FLAME}}~\cite{zhmzm2022flame} (trainable weights + BatchNorm statistics, Euclidean HDBSCAN on cosine-distance rows). We also cross-check \texttt{hdbscan}~0.8.44 against \texttt{scikit-learn}'s native \texttt{HDBSCAN}.

\subsection{Threat Model, Audit Regimes, and Reproducibility}
We evaluate unscaled ($\gamma{=}1.0$), fixed-trigger data-poisoning backdoors targeting class~$0$ with $25\%$ poisoned samples per mini-batch under two patch geometries: \textbf{BadNets} ($4{\times}4$ corner patch)~\cite{gu2019badnets} and \textbf{DBA} (four $2{\times}4$ distributed sub-triggers evaluated on the composite trigger)~\cite{xie2020dba}. To answer RQ2 and disentangle update norm from malicious intent, training stage, data skew, and implementation choices, we design four progressively realistic audit regimes (complete hyperparameters, dataset sizes, warmup schedules, and per-seed tables appear in the Supplemental Material):
\begin{itemize}[leftmargin=*,itemsep=1pt,topsep=2pt]
    \item \emph{Controlled Mixed-Budget Probe (Section~\ref{sec:core}):} To orthogonally decouple intent from update magnitude within one round, we assign paired step roles (Ben-$k$/Mal-$k$: honest/malicious with $k$ local steps; $1{\times}$Ben-120, $1{\times}$Mal-120, $1{\times}$Ben-low, $1{\times}$Mal-low, $6{\times}$Ben-40) on balanced IID partitions after clean FedAvg warmup.
    \item \emph{Converged-Checkpoint Regime (Section~\ref{sec:core}):} Because prior evaluations often test FLAME near convergence where honest gradients shrink, we audit a $100$-round converged CIFAR-10 checkpoint ($86.9\%$ clean accuracy, ACC) across attacker budgets $k \in \{5,10,20,40\}$ ($2{\times}$Mal-$k$ vs.\ $8{\times}$Ben-40, $\sigma_n{=}0.001$) to test whether low-budget attackers still slip inside the benign norm shell.
    \item \emph{Natural Data-Volume Heterogeneity (Section~\ref{sec:gen}):} To rule out the concern that artificial step assignments manufacture norm differences, every client trains for an identical $E{=}5$ local epochs under Dirichlet ($\alpha_D{=}0.5$) data skew ($2$ malicious + $8$ honest per round) so norms vary naturally with local sample volume.
    \item \emph{Cross-Implementation Non-IID Audit (Section~\ref{sec:gen}):} To verify that the mechanism transcends codebase specifics under realistic heterogeneity, we compare all four implementations over $80$ Dirichlet ($\alpha_D{=}0.5$) CIFAR-10 rounds ($2{\times}$Mal-20 vs.\ $8{\times}$Ben-40) in both closed-loop runs and fixed-trajectory scaling replay ($\gamma{=}1\to 3$).
\end{itemize}
Multi-seed runs control partitioning, initialization, client sampling, and batch order; we report final-round ACC, non-target backdoor ASR, and cumulative role rejection rates as mean $\pm$ sample SD (\texttt{ddof=1}), with per-seed traces and last-$5$-round averages in the Supplemental Material.

\section{Geometric Analysis of Norm Bias}
\label{sec:theory}

\subsection{Tangent-Space Collapse and Norm-Order Selection}

\begin{figure}[t]
  \centering
  \includegraphics[width=\columnwidth]{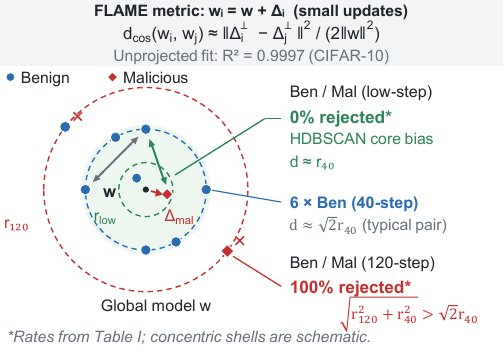}
  \caption{Concentric-shell geometry of FLAME's absolute-weight cosine distance. Small updates around anchor $w$ collapse cosine angles to squared tangent-plane separation (Lemma~\ref{lem:collapse}). Under near-orthogonality, the tangent-plane Euclidean separation $d_\perp = \|\Delta_i^\perp - \Delta_j^\perp\|_2$ places inner-shell clients closer to typical honest peers ($d_\perp = \sqrt{r_{\mathrm{low}}^2 + r_{40}^2} \approx 1.18\,r_{40}$, schematically labeled $d \approx r_{40}$ in the inset) than honest peers sit to one another ($d_\perp \approx \sqrt{2}\,r_{40}$), whereas outer-shell honest clients sit farther away. Inset rates correspond to CIFAR-10 in Table~\ref{tab:main}.}
  \label{fig:schematic}
\end{figure}

FLAME motivates cosine clustering by arguing that cosine distances are unaffected even if an adversary scales up model updates~\cite[Section~4.3.1]{nguyen2022flame}. That invariance holds only for relative updates $\Delta_i$, whereas FLAME compares absolute weights $w_i = w + \Delta_i$. \textbf{Core takeaway:} we prove below that this mismatch collapses Stage~1 cosine distance into $d_{\cos}(w_i, w_j) \approx (r_i^2 + r_j^2)/(2W^2)$, turning HDBSCAN into an update-norm filter (Proposition~\ref{prop:shell}).

First, Lemma~\ref{lem:collapse} shows that around a large shared anchor $w$ ($W{=}\|w\|_2$, $\epsilon_i{=}r_i/W \ll 1$), spherical angles collapse into tangent-plane Euclidean distances---geometrically, each update norm $r_i{=}\|\Delta_i\|_2$ acts as a radial distance placing clients on concentric shells around $w$ (Fig.~\ref{fig:schematic}):

\begin{lemma}[Second-Order Tangent-Space Collapse]
\label{lem:collapse}
Decompose $\Delta_i = \Delta_i^{\parallel} + \Delta_i^{\perp}$ with $\Delta_i^{\parallel} = \frac{\langle \Delta_i, w\rangle}{\|w\|_2^2}w$ and $\langle \Delta_i^{\perp}, w\rangle = 0$. As $\epsilon = \max_i r_i/\|w\|_2 \to 0$,
\begin{equation}
\label{eq:taylor}
d_{\cos}(w_i, w_j) = \frac{\|\Delta_i^{\perp} - \Delta_j^{\perp}\|_2^2}{2\|w\|_2^2} + \mathcal{O}(\epsilon^3).
\end{equation}
\end{lemma}
\begin{proof}
Let $\hat{w} = w/\|w\|_2$ and $u_i = \Delta_i/\|w\|_2 = \alpha_i\hat{w} + u_i^{\perp}$ with $\alpha_i = \langle u_i, \hat{w}\rangle$, $\langle u_i^{\perp}, \hat{w}\rangle = 0$, $|\alpha_i|\le \epsilon$, and $\|u_i^{\perp}\|_2 \le \epsilon$. Then
\begin{align*}
\|\hat{w}+u_i\|_2 &= \sqrt{(1+\alpha_i)^2 + \|u_i^{\perp}\|_2^2} \\
&= (1+\alpha_i)\bigl(1 + \tfrac{1}{2}\|u_i^{\perp}\|_2^2 + \mathcal{O}(\epsilon^3)\bigr),
\end{align*}
and $\langle \hat{w}+u_i, \hat{w}+u_j\rangle = (1+\alpha_i)(1+\alpha_j) + \langle u_i^{\perp}, u_j^{\perp}\rangle$. Dividing out $(1+\alpha_i)(1+\alpha_j)$ gives $\frac{\langle u_i^{\perp}, u_j^{\perp}\rangle}{(1+\alpha_i)(1+\alpha_j)} = \langle u_i^{\perp}, u_j^{\perp}\rangle + \mathcal{O}(\epsilon^3)$ since $|\alpha_i|,|\alpha_j|\le \epsilon$ and $|\langle u_i^{\perp}, u_j^{\perp}\rangle|\le \epsilon^2$, so
\begin{align*}
\frac{\langle \hat{w}+u_i, \hat{w}+u_j\rangle}{\|\hat{w}+u_i\|_2\,\|\hat{w}+u_j\|_2}
&= \bigl(1 + \langle u_i^{\perp}, u_j^{\perp}\rangle + \mathcal{O}(\epsilon^3)\bigr)\\
&\;\times \bigl(1 - \tfrac{1}{2}\|u_i^{\perp}\|_2^2 - \tfrac{1}{2}\|u_j^{\perp}\|_2^2 + \mathcal{O}(\epsilon^3)\bigr)\\
&= 1 - \tfrac{1}{2}\|u_i^{\perp} - u_j^{\perp}\|_2^2 + \mathcal{O}(\epsilon^3).
\end{align*}
Subtracting from $1$ yields Eq.~\eqref{eq:taylor}, with remainder $\mathcal{O}\bigl((|\alpha_i|{+}|\alpha_j|)\epsilon^2 + \epsilon^4\bigr)$.
\end{proof}

Expanding Eq.~\eqref{eq:taylor}'s numerator gives $\|\Delta_i^{\perp} - \Delta_j^{\perp}\|_2^2 = \|\Delta_i^{\perp}\|_2^2 + \|\Delta_j^{\perp}\|_2^2 - 2\langle \Delta_i^{\perp}, \Delta_j^{\perp}\rangle$ (Fig.~\ref{fig:schematic}), which by itself does not rule out collinear updates (e.g., updates aligned with $w$, where $\Delta_i^\perp{=}0$). In high-dimensional FL, however, two empirically supported geometric conditions govern these terms: \textbf{(P1)~High-dimensional pairwise near-orthogonality}, meaning distinct clients' updates are nearly orthogonal ($|\langle \Delta_i, \Delta_j\rangle| \ll r_i r_j$ for $i \ne j$~\cite{bagdasaryan2020backdoor,charles2021largecohort,li2023revisiting}); and \textbf{(P2)~Negligible radial alignment with $w$}, motivated by gradient--weight orthogonality for scale-invariant parameters~\cite{arora2019theoretical,heo2021adamp} and rotational equilibrium~\cite{kosson2024rotational}, so $\|\Delta_i^{\parallel}\|_2 \ll r_i$ and $\|\Delta_i^{\perp}\|_2^2 = r_i^2 - \|\Delta_i^{\parallel}\|_2^2 \approx r_i^2$ (verified on full-model FL updates in Supplemental Table~II). Combining (P1)--(P2) gives $\langle \Delta_i^{\perp}, \Delta_j^{\perp}\rangle = \langle \Delta_i, \Delta_j\rangle - \langle \Delta_i^{\parallel}, \Delta_j^{\parallel}\rangle \approx 0$ and yields our central collapse identity (step-by-step derivation in Supplemental Section~I-D):
\begin{equation}
\label{eq:radius_dom}
\begin{aligned}
d_{\cos}(w_i, w_j) &= \frac{r_i^2 + r_j^2}{2W^2} \\
&\quad + \mathcal{O}\!\left(\frac{|\langle \Delta_i^{\perp}, \Delta_j^{\perp}\rangle| + \|\Delta_i^{\parallel}\|_2^2 + \|\Delta_j^{\parallel}\|_2^2}{W^2} + \epsilon^3\right).
\end{aligned}
\end{equation}
\textbf{Takeaway:} Under (P1)--(P2), the cross-product and radial correction terms become small relative to the squared-norm sum, making client update norms $r_i$ and $r_j$ the dominant contributors to FLAME's Stage~1 distance. Under exact orthogonality, we characterize FLAME's clustering output directly without Taylor approximation:

\begin{proposition}[Exact Norm-Order Selection under \texttt{hdbscan}]
\label{prop:shell}
Let $W = \|w\|_2 > 0$. Suppose $\Delta_i \perp w$ and $\Delta_i \perp \Delta_j$ for $i \ne j$, with distinct norms $r_1 < \cdots < r_n$. Under FLAME's \texttt{hdbscan}~0.8.44 settings (\texttt{min\_samples}$=1$, \texttt{min\_cluster\_size}$=m=\lfloor n/2\rfloor{+}1$, \texttt{allow\_single\_cluster=True}, Excess-of-Mass (EOM) selection with $\alpha_H{=}1$ and zero selection epsilon), the accepted set is \emph{exactly} $\{1,\ldots,m\}$.
\end{proposition}
\begin{proof}
For $i\ne j$, $d_{ij} = 1 - W^2 / \bigl(\sqrt{W^2+r_i^2}\sqrt{W^2+r_j^2}\bigr)$. Because $r_1 < \cdots < r_n$, every $j>1$ attains its unique nearest neighbor at point~$1$, with strictly increasing edge weights $t_j = d_{1j}$ for $j=2,\ldots,n$. With \texttt{min\_samples}$=1$, core distances satisfy $c_i = \min_{k\ne i} d_{ik} \le d_{ij}$, so mutual reachability distance equals $d_{ij}$. By the minimum spanning tree (MST) cut property, the unique MST is the star centered at point~$1$ with edges $(1,j)$ of weights $t_2 < \cdots < t_n$. Single-linkage merges form strictly nested clusters $C_k = \{1,\ldots,k\}$ at scale $t_k$. Because $m > n/2$, no split can yield two children of size at least $m$; condensation retains only the root cluster, from which points $j > m$ fall out individually as noise at $\lambda_j = 1/t_j$, while all $m$ points in $C_m$ persist until termination $\lambda_* = 1/t_m$. Under \texttt{hdbscan}~0.8.44's single-cluster EOM root-labeling rule (implementation details in Supplemental Section~I-C), points reaching $\lambda_*$ receive label~$0$ and earlier departures receive $-1$, returning $C_m = \{1,\ldots,m\}$.
\end{proof}
Strongly aligned outer-shell collusion constitutes a non-orthogonal boundary case outside Proposition~\ref{prop:shell}.

\subsection{Empirical Regime Verification and Practical Consequences}
Two separate mechanisms govern FLAME's Stage~1 behavior in our audited regimes: HDBSCAN's single-cluster root-pruning typically retains $m$ clients even without attackers (exact under Proposition~\ref{prop:shell}), while the absolute-weight cosine metric governs \emph{which} clients survive. Three practical consequences follow:
\begin{enumerate}[leftmargin=*,itemsep=1pt,topsep=2pt]
    \item \emph{Empirical Regime Validity Across Convergence:} Do the small-update and weak-alignment conditions hold during neural network training? They hold and \emph{strengthen} as training converges. Across zero-attacker CIFAR-10 snapshots from early training to convergence (Supplemental Table~II), relative step size $\epsilon$ shrinks from ${\approx}0.14$ to $0.03$, mean pairwise update cosine drops from $0.05$ to $0.01$, and mean radial ratio $|\cos(w,\Delta_i)|$ drops from $0.066$ to $0.027$; the star MST holds across all converged seeds, with \texttt{hdbscan} and \texttt{scikit-learn} retaining $6/10$ clients (a star MST alone does not guarantee exact norm-order selection, as residual angles can reorder nearly tied norms).
    \item \emph{Structural Clipping Neutralization:} Under Proposition~\ref{prop:shell}, Stage~1 admits the $m = \lfloor n/2\rfloor{+}1$ smallest-norm updates, while Stage~2 clips to the round median $S = \mathrm{median}_j(r_j)$. For odd $n$, $S = r_m$, so none of the $m$ admitted updates is clipped; for even $n$, $S = (r_{m-1}+r_m)/2$ lies between $r_{m-1}$ and $r_m$, so at most the $m$-th admitted update is clipped. Rather than working in tandem, Stage~1 structurally neutralizes Stage~2: admitted low-norm attackers ($r_{\mathrm{mal}} \le S$) bypass clipping by construction, while large-norm honest uploads are discarded before clipping ever applies.
    \item \emph{Conditional Admission vs.\ Relative Norm:} Proposition~\ref{prop:shell} governs admission by individual norm rank ($r_i$ relative to the $m$-th order statistic $r_{(m)}$), meaning malicious updates do \emph{not} inherently exceed equal-budget honest norms unless clean gradients have already decayed. Across regimes, malicious rejection therefore flips sharply as $\bar{r}_{\mathrm{mal}}/\bar{r}_{\mathrm{ben}}$ crosses~$1$, while admission near $r_{(m)}$ remains sensitive to residual geometry. This explains why prior benchmarks saw strong FLAME detection when attackers trained more epochs~\cite{nguyen2022flame,ye2025breaking}, targeted converged models~\cite{nguyen2023flamev5}, or scaled updates~\cite{bagdasaryan2020backdoor} (all pushing $r_{\mathrm{mal}} > r_{\mathrm{ben}}$), and why homogeneous honest benchmarks rarely flagged the modest $1\text{--}2$~pp accuracy cost of dropping $40\%$ of honest updates.
\end{enumerate}

This geometric analysis yields three testable predictions: (i)~malicious rejection should flip sharply as update norm crosses the benign shell, even on converged models; (ii)~attackers sitting on the selection boundary should exhibit history-dependent hysteresis; and (iii)~intervening on update norm alone should causally reverse defense outcomes. Section~\ref{sec:core} tests each prediction directly.

\section{Core Empirical Audit and Causal Isolation}
\label{sec:core}

\begin{table*}[t]
\centering\renewcommand{\arraystretch}{1.01}\setlength{\tabcolsep}{3.5pt}
\caption{Three-seed primary audit on early ($R{=}20$) mixed-budget probes and converged ($R{=}100$, $86.9\%$ ACC) CIFAR-10 checkpoints (Paper Alg.~1, $\sigma_n{=}0.001$; mean $\pm$ SD, \textnormal{\texttt{ddof=1}}). \emph{Clip+Noise Only}: Stage~2--3 only; rightmost column: unprojected Taylor fit $R^2$ ($\|\Delta_i{-}\Delta_j\|_2^2/(2\|w\|_2^2)$) or mean $r{=}\bar{r}_{\mathrm{mal}}/\bar{r}_{\mathrm{ben}}$.}
\label{tab:main}
\resizebox{\textwidth}{!}{%
\begin{tabular}{llcccccccc}
\toprule
\textbf{Dataset / Regime} & \textbf{Defense Variant ($\sigma_n{=}0.001$)} & \textbf{Ben-120} & \textbf{Mal-120} & \textbf{Ben-low} & \textbf{Mal-low} & \textbf{Ben-40} & \textbf{ACC (\%)} & \textbf{ASR (\%)} & \textbf{$R^2$ / $r_{\text{ratio}}$} \\
\midrule
CIFAR-10 Early ($R{=}20$) & No Defense (FedAvg, low=20) & 0.0$\pm$0.0 & 0.0$\pm$0.0 & 0.0$\pm$0.0 & 0.0$\pm$0.0 & 0.0$\pm$0.0 & 83.86$\pm$0.47 & 95.19$\pm$0.50 & 0.9988 \\
CIFAR-10 Early ($R{=}20$) & Clip+Noise Only & 0.0$\pm$0.0 & 0.0$\pm$0.0 & 0.0$\pm$0.0 & 0.0$\pm$0.0 & 0.0$\pm$0.0 & 82.20$\pm$0.69 & 90.47$\pm$2.38 & 0.9990 \\
CIFAR-10 Early ($R{=}20$) & FLAME Abs-Cos (low=20) & \textbf{100.0}$\pm$0.0 & \textbf{100.0}$\pm$0.0 & \textbf{0.0}$\pm$0.0 & \textbf{0.0}$\pm$0.0 & 33.3$\pm$0.0 & 79.00$\pm$1.40 & \textbf{92.81}$\pm$0.59 & 0.9997 \\
CIFAR-10 Early ($R{=}20$) & Smallest-6-Norm (low=20) & \textbf{100.0}$\pm$0.0 & \textbf{100.0}$\pm$0.0 & \textbf{0.0}$\pm$0.0 & \textbf{0.0}$\pm$0.0 & 33.3$\pm$0.0 & 78.69$\pm$1.16 & \textbf{92.85}$\pm$0.28 & 0.9997 \\
CIFAR-10 Early ($R{=}20$) & Update Delta-Cos (low=20) & 16.7$\pm$3.8 & 19.2$\pm$5.2 & 54.2$\pm$8.8 & 25.8$\pm$3.8 & 36.1$\pm$3.6 & 80.00$\pm$1.03 & \textbf{95.45}$\pm$0.59 & 0.9997 \\
\midrule
CIFAR-10 Conv.\ ($R{=}100$) & No Defense / FLAME (Mal-5) & --- & --- & --- & \textbf{0.0}$\pm$0.0 & 50.0$\pm$0.0 & 87.24 / 86.40 & 65.04 / \textbf{86.37} & $r{=}0.264$ \\
CIFAR-10 Conv.\ ($R{=}100$) & No Defense / FLAME (Mal-10) & --- & --- & --- & \textbf{0.0}$\pm$0.0 & 50.0$\pm$0.0 & 87.60 / 86.75 & 91.59 / \textbf{93.96} & $r{=}0.414$ \\
CIFAR-10 Conv.\ ($R{=}100$) & Update Delta-Cos (Mal-10) & --- & --- & --- & 87.5$\pm$2.5 & 23.0$\pm$1.0 & 87.15$\pm$0.55 & 6.55$\pm$3.94 & $r{=}0.805$ \\
CIFAR-10 Conv.\ ($R{=}100$) & No Defense / FLAME (Mal-20) & --- & --- & --- & \textbf{100.0}$\pm$0.0 & 25.0$\pm$0.0 & 87.51 / 87.03 & 94.50 / 1.69 & $r{=}1.569$ \\
CIFAR-10 Conv.\ ($R{=}100$) & No Defense / FLAME (Mal-40) & --- & --- & --- & \textbf{100.0}$\pm$0.0 & 25.0$\pm$0.0 & 87.51 / 87.17 & 95.62 / 1.56 & $r{=}2.171$ \\
\midrule
FMNIST (LeNet-CNN) & No Defense (FedAvg, low=20) & 0.0$\pm$0.0 & 0.0$\pm$0.0 & 0.0$\pm$0.0 & 0.0$\pm$0.0 & 0.0$\pm$0.0 & 90.22$\pm$0.08 & 98.92$\pm$0.05 & 0.9832 \\
FMNIST (LeNet-CNN) & FLAME Abs-Cos (low=20, $\bar{r}_{\text{mal}}{>}\bar{r}_{40}$) & \textbf{100.0}$\pm$0.0 & \textbf{100.0}$\pm$0.0 & \textbf{0.0}$\pm$0.0 & \textbf{100.0}$\pm$0.0 & 16.7$\pm$0.0 & 89.88$\pm$0.11 & 0.38$\pm$0.23 & 0.9803 \\
FMNIST (LeNet-CNN) & FLAME Abs-Cos (low=5, $\bar{r}_{\text{mal}}{<}\bar{r}_{40}$) & \textbf{100.0}$\pm$0.0 & \textbf{100.0}$\pm$0.0 & \textbf{0.0}$\pm$0.0 & \textbf{0.0}$\pm$0.0 & 33.3$\pm$0.0 & 89.44$\pm$0.16 & \textbf{65.11}$\pm$6.63 & 0.9810 \\
FMNIST (LeNet-CNN) & Smallest-6-Norm (low=5) & \textbf{100.0}$\pm$0.0 & \textbf{100.0}$\pm$0.0 & \textbf{0.0}$\pm$0.0 & \textbf{0.0}$\pm$0.0 & 33.3$\pm$0.0 & 89.43$\pm$0.08 & \textbf{65.07}$\pm$6.66 & 0.9810 \\
FMNIST (LeNet-CNN) & Update Delta-Cos (low=20) & 40.8$\pm$3.8 & 43.3$\pm$3.8 & 24.2$\pm$5.2 & 36.7$\pm$6.3 & 31.9$\pm$1.7 & 89.84$\pm$0.12 & \textbf{97.89}$\pm$0.44 & 0.9808 \\
\bottomrule
\end{tabular}}
\end{table*}

\begin{figure*}[t]
  \centering
  \includegraphics[width=0.86\textwidth]{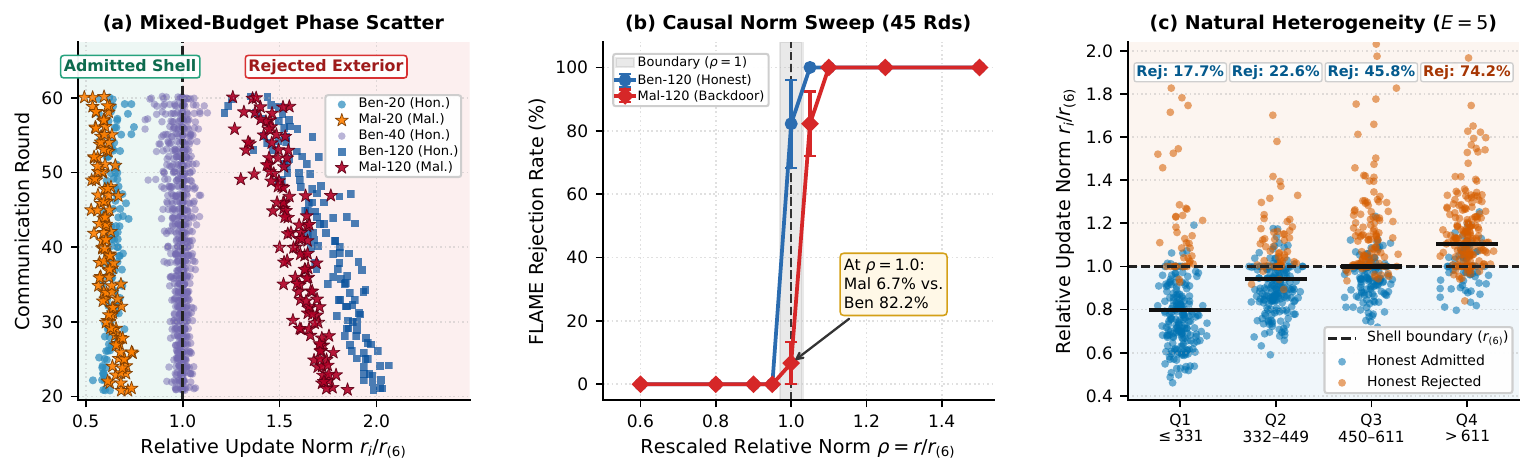}
  \vspace{-3pt}
  \caption{Core empirical evidence for FLAME's update-norm bias (Paper Alg.~1, $\sigma_n{=}0.001$). (a)~Mixed-budget phase scatter ($3$ seeds): FLAME splits uploads along $r_{(6)}$ regardless of identity; once implanted, Mal-120 sits left of Ben-120 and Mal-20 sits left of Ben-20 after round~$30$. (b)~Fixed-trajectory norm sweep ($45$ rounds): rescaling along fixed directions flips rejection from $0\%$ to $100\%$ across $\rho{=}1.0$ (Mal $6.7\%$ vs.\ Ben $82.2\%$). (c)~Natural heterogeneity ($E{=}5$, $\alpha_D{=}0.5$): larger honest cohorts cross $r_{(6)}$ with rising rejection (uploads pooled across $3$ seeds by size quartile; per-seed quartile means in Table~\ref{tab:gen}).}
  \label{fig:summary}
\end{figure*}

\begin{figure*}[t]
  \centering
  \includegraphics[width=0.85\textwidth]{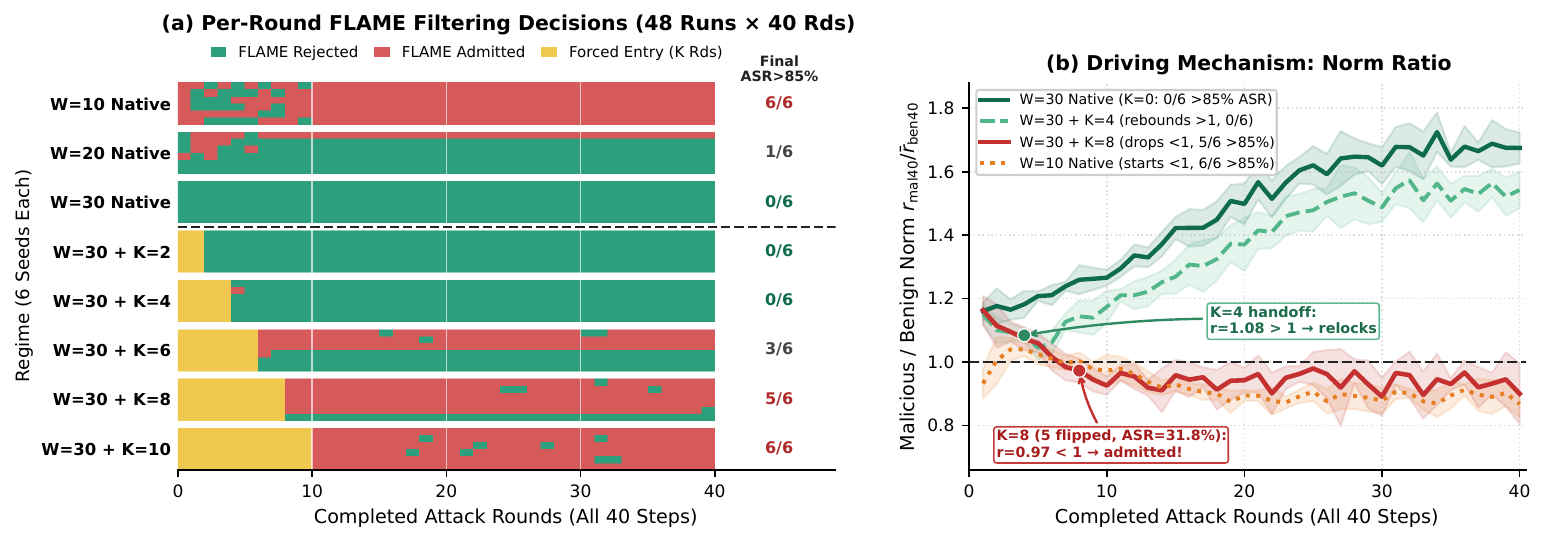}
  \vspace{-3pt}
  \caption{Pretraining phase transition and $W{=}30$ forced-entry dose-response ($40$-step budgets, $6$ Mal-40 seeds, $\sigma_n{=}0.001$; Supp.\ Table~V). (a)~Per-round FLAME decisions ($48{\times}40$ rounds; green: rejected; red: admitted; gold: $K$-round forced entry): warmup shifts $>85\%$ ASR outcomes $6/6{\to}1/6{\to}0/6$ ($W{=}10,20,30$), while $K{\in}\{2,4,6,8,10\}$ flips $0/6, 0/6, 3/6, 5/6, 6/6$. (b)~Driving norm ratio $r_{\mathrm{mal40}}/\bar{r}_{\mathrm{ben40}}$: $W{=}10$ starts ${<}1$; $W{=}30$ starts ${>}1$; $K{=}4$ relocks ($1.08{>}1$), whereas $K{=}8$ ($5$ flipped: ASR $31.8\%$, $r{=}0.97{<}1$; $6$-seed mean $30.4\%$, $0.98$) triggers self-admission.}
  \label{fig:hysteresis}
\end{figure*}

\begin{table*}[t]
\centering\setlength{\tabcolsep}{4.8pt}
\caption{Three-seed direction-preserving norm-matching controls on CIFAR-10 IID (Paper Alg.~1, $\sigma_n{=}0.001$; mean $\pm$ SD). Honest clients are never rescaled; G1/G2 shrink attackers to $\bar{r}(\text{Ben-20})$, whereas G3 amplifies attackers to $\bar{r}(\text{Ben-120})$. \emph{Ref Rej.}: reference honest cohort rejection; \emph{Mal.\ Above $S$}: malicious uploads exceeding median $S$.}
\label{tab:rm}
\resizebox{\textwidth}{!}{%
\begin{tabular}{llccccccc}
\toprule
\textbf{Group ($n{=}10$/Round)} & \textbf{Condition} & \textbf{$\bar{\gamma}$} & \textbf{Mal $r$ (Raw$\to$Match)} & \textbf{Mal Rej.\ (\%)} & \textbf{Ref Rej.\ (\%)} & \textbf{Mal.\ Above $S$} & \textbf{ACC (\%)} & \textbf{ASR (\%)} \\
\midrule
G1: $2{\times}$Mal-120 + $2{\times}$Ben-20 + $6{\times}$Ben-40 & Raw ($\gamma{=}1$) & 1.000 & 6.22 $\to$ 6.22 & \textbf{100.0}$\pm$0.0 & 0.0$\pm$0.0 & 240/240 & 79.00$\pm$1.46 & 2.70$\pm$0.54 \\
G1: $2{\times}$Mal-120 + $2{\times}$Ben-20 + $6{\times}$Ben-40 & Matched to $r(\text{Ben-20})$ & 0.431 & 5.59 $\to$ 2.28 & \textbf{0.0}$\pm$0.0 & 0.0$\pm$0.0 & 0/240 & 78.56$\pm$1.26 & \textbf{96.73}$\pm$0.35 \\
\midrule
G2: $2{\times}$Mal-40 + $2{\times}$Ben-20 + $6{\times}$Ben-40 & Raw ($\gamma{=}1$) & 1.000 & 3.15 $\to$ 3.15 & 5.8$\pm$5.1 & 0.0$\pm$0.0 & 20/240 & 78.67$\pm$1.07 & 96.47$\pm$0.32 \\
G2: $2{\times}$Mal-40 + $2{\times}$Ben-20 + $6{\times}$Ben-40 & Matched to $r(\text{Ben-20})$ & 0.710 & 3.16 $\to$ 2.21 & \textbf{0.0}$\pm$0.0 & 0.0$\pm$0.0 & 0/240 & 78.03$\pm$1.19 & \textbf{96.23}$\pm$0.38 \\
\midrule
G3: $2{\times}$Mal-20 + $2{\times}$Ben-120 + $6{\times}$Ben-40 & Raw ($\gamma{=}1$) & 1.000 & 2.04 $\to$ 2.04 & \textbf{0.0}$\pm$0.0 & 100.0$\pm$0.0 & 0/240 & 78.69$\pm$1.15 & \textbf{95.11}$\pm$0.37 \\
G3: $2{\times}$Mal-20 + $2{\times}$Ben-120 + $6{\times}$Ben-40 & Amplified to $r(\text{Ben-120})$ & 1.731 & 3.23 $\to$ 5.94 & \textbf{100.0}$\pm$0.0 & 100.0$\pm$0.0 & 240/240 & 80.22$\pm$1.60 & 2.08$\pm$0.10 \\
\bottomrule
\end{tabular}}
\end{table*}

\subsection{Primary Audit and Audited Training-Stage Regimes}
Table~\ref{tab:main} and Fig.~\ref{fig:summary}(a) confirm our first geometric prediction ($\sigma_n{=}0.001$). On early CIFAR-10, nearly orthogonal updates make the unprojected Taylor fit track exact cosine distance almost perfectly ($R^2{=}0.9997$). Thus FLAME acts as a sharp norm switch: discarding all high-budget uploads while admitting all low-budget ones ($92.8\%$ ASR). Replacing HDBSCAN with the two-line \texttt{Smallest-6-Norm} baseline (retaining the $6$ smallest-norm updates) reproduces identical role rejections and nearly identical ASR.

Crucially, this norm bias persists after the model matures (Table~\ref{tab:main}, middle; $100$-round converged CIFAR-10). Because honest gradients shrink near convergence, larger attacker budgets (Mal-20/40) overshoot the benign shell and are fully rejected; trimming attacker budget to $5$ or $10$ steps moves poisoned updates back inside the shell, flipping rejection from $100\%$ to $0\%$ and driving ASR above $86\%\text{--}94\%$. Strikingly, FLAME makes low-budget attacks \emph{worse} than no defense: discarding half of honest peers while retaining inner-shell attackers lifts the malicious aggregation share from $20\%$ ($2/10$) to $33\%$ ($2/6$). Here, switching to \texttt{Update Delta-Cos} (clustering $\Delta_i$ directly) recovers partial selectivity against Mal-10 as honest gradients decay---unlike its early/heterogeneous failure below. Fashion-MNIST shows the same boundary: trimming attackers from $20$ to $5$ steps flips FLAME from blocking to admitting ($0.4\% \to 65.1\%$ ASR), tracked verbatim by \texttt{Smallest-6-Norm}.

\subsection{Pretraining Phase Transition and Closed-Loop Hysteresis}
Why does FLAME still appear effective in budget-matched evaluations ($40$ vs.\ $40$ steps), especially on pretrained models~\cite{nguyen2023flamev5}? Crucially, backdoors do \emph{not} inherently produce larger update norms than honest training. On unconverged models, equal-budget poisoned updates can have comparable or smaller norms than honest ones; once implanted, fitting a simple trigger is easier than improving clean accuracy, so poisoned norms drop \emph{below} equal-budget honest peers (Fig.~\ref{fig:summary}(a): Mal-120 sits left of Ben-120, and Mal-20 sits left of Ben-20 after round~$30$). FLAME's pretrained gains instead reflect a transient \emph{convergence asymmetry}: honest gradients shrink as clean training matures while an unseen trigger starts from zero, temporarily pushing $r_{\mathrm{mal40}} > \bar{r}_{\mathrm{ben40}}$. Early rejections then let clean rounds shrink $\bar{r}_{\mathrm{ben40}}$ further while the attacker relearns from scratch (locking it out), whereas early admissions implant the trigger and collapse its maintenance norm inside the benign shell (locking it in).

Six-seed equal-budget sweeps ($40$ vs.\ $40$ steps, $\sigma_n{=}0.001$; Fig.~\ref{fig:hysteresis}, Supp.\ Table~V) verify both halves. Extending warmup $W$ from $10$ to $20$ and $30$ shifts initial $r_{\mathrm{mal40}}/\bar{r}_{\mathrm{ben40}}$ across~$1$ ($0.93 \to 1.03 \to 1.16$), turning $6/6$ failures at $W{=}10$ ($89.9\%\text{--}95.5\%$ ASR) into bifurcation at $W{=}20$ ($5/6$ locked vs.\ \texttt{seed2027} at $93.4\%$, reversed to $2.6\%$ by $6$-round lock-out) and $6/6$ lock-out at $W{=}30$ ($100\%$ rejection). Conversely, server-side causal interventions forcing $K{\in}\{2,4,6,8,10\}$ initial $40$-step admissions on $W{=}30$ before restoring native FLAME flip $0/6, 0/6, 3/6, 5/6$, and $6/6$ seeds ($92.2\%\text{--}94.7\%$ ASR at $K{=}10$). Short windows ($K{=}2,4$) leave handoff norm ratios $>1.06$ and relock, whereas once $K{=}6\text{--}8$ pulls norm ratios below~$1$ at still-low ASR ($11.4\%\text{--}18.1\%$ for flipped $K{=}6$; $31.8\%$, $r{=}0.97$ across the $5$ flipped $K{=}8$ seeds, $6$-seed mean $30.4\%$/$0.98$, with \texttt{seed2025} at $1.007$ relocking), native FLAME self-admits subsequent rounds and drives ASR above $91\%$. Pretrained robustness thus reflects transient norm asymmetry, not backdoor detection.

\subsection{Causal Isolation: Norm Sweeps, Zero-Attacker, and Overfitting}
Four controlled interventions isolate update norm from malicious direction, trajectory drift, and local step counts:
\begin{itemize}[leftmargin=*,itemsep=5pt plus 3pt minus 1pt,topsep=4pt plus 2pt minus 1pt]
    \item \textbf{Closed-Loop Norm Matching (Table~\ref{tab:rm}):} To test whether update direction or norm drives closed-loop survival, we rescale malicious updates along their exact direction to a benign reference norm. Shrinking Mal-120 to $r(\text{Ben-20})$ drops rejection from $100\%$ to $0\%$ and lifts ASR from $2.7\%$ to $96.7\%$; conversely, amplifying Mal-20 to $r(\text{Ben-120})$ flips rejection from $0\%$ to $100\%$ and collapses ASR to $2.1\%$.
    \item \textbf{Fixed-Trajectory Norm Sweeps:} To rule out closed-loop trajectory drift, we replay $45$ mixed-budget rounds over $\rho = r / r_{(6)} \in [0.60, 1.50]$ ($r_{(6)}$: $6$th smallest norm among the $9$ unperturbed peers; Fig.~\ref{fig:summary}(b), Supplemental Table~IV). Both Mal-120 and Ben-120 flip cleanly from $0\%$ rejection ($\rho \le 0.95$) to $100\%$ ($\rho \ge 1.10$) as their norm crosses the shell boundary. Right at the boundary ($\rho{=}1.00$), malicious updates are rejected far \emph{less} often than honest ones ($6.7\%$ vs.\ $82.2\%$), confirming that even residual directional geometry fails to confer backdoor selectivity. Middle-shell matching shows the same boundary transitions (Supplemental Section~III).
    \item \textbf{Zero-Attacker All-Benign Controls (Table~\ref{tab:zero}):} To verify that exclusion requires no malicious behavior at all, we run all-benign controls ($0\%$ attackers). FLAME still discards every Ben-120 upload and $40\%$ of uniform Ben-40 uploads, lowering clean ACC by $2.2\text{--}2.4$~pp relative to FedAvg.
    \item \textbf{Data-Augmentation Overfitting Ablation (Table~\ref{tab:zero}):} To rule out the alternative explanation that FLAME reacts to local step counts rather than update norm, we keep the $120$- vs.\ $40$-step budgets unchanged and simply disable data augmentation, causing small local datasets to overfit and naturally contracting $r_{\mathrm{ben120}}$ toward $r_{\mathrm{ben40}}$. Ben-120 rejection promptly drops from $100\%$ to $46.2\%$, proving that norm---not step count---drives clustering.
\end{itemize}

\begin{table*}[t]
\centering\footnotesize\renewcommand{\arraystretch}{1.05}\setlength{\tabcolsep}{4pt}
\caption{Three-seed zero-attacker all-benign controls and data-augmentation overfitting ablation on CIFAR-10 IID ($0\%$ malicious clients; Paper Alg.~1, $\sigma_n{=}0.001$; mean $\pm$ sample SD, \textnormal{\texttt{ddof=1}}). FedAvg clean baselines are included for direct accuracy comparison.}
\label{tab:zero}
\resizebox{\textwidth}{!}{%
\begin{tabular}{lcccc}
\toprule
\textbf{All-Benign Control ($0\%$ Mal)} & \textbf{Ben-120 Rej.\ (\%)} & \textbf{Ben-40 Rej.\ (\%)} & \textbf{Norms ($r_{120}$ / $r_{40}$) or Diagnostic} & \textbf{ACC (\%)} \\
\midrule
Mixed FedAvg Baseline ($2{\times}$120, $2{\times}$20, $6{\times}$40) & 0.0$\pm$0.0 & 0.0$\pm$0.0 & Retained: 10.0/10 & 82.93$\pm$0.83 \\
Mixed FLAME ($\sigma_n{=}0.001$, $2{\times}$120, $2{\times}$20, $6{\times}$40) & \textbf{100.0}$\pm$0.0 & 33.3$\pm$0.0 & Taylor $R^2{=}0.9997$ (Retained: 6.0/10) & 80.51$\pm$0.83 \\
Uniform FedAvg / FLAME ($\sigma_n{=}0.001$, $10{\times}$Ben-40) & --- & 0.0 / \textbf{40.0}$\pm$0.0 & Retained: 10.0 / 6.0 every round & 83.05 / 80.87 \\
\midrule
Augmentation On FLAME ($\sigma_n{=}0.001$, $2{\times}$120, $8{\times}$40) & \textbf{100.0}$\pm$0.0 & 25.0$\pm$0.0 & 5.930$\pm$0.032 / 3.506$\pm$0.034 & 81.46$\pm$0.62 \\
Augmentation Off FLAME ($\sigma_n{=}0.001$, $2{\times}$120, $8{\times}$40) & \textbf{46.2}$\pm$2.5 & 38.4$\pm$0.6 & 4.565$\pm$0.084 / 4.332$\pm$0.070 & 73.55$\pm$0.64 \\
\bottomrule
\end{tabular}}
\end{table*}

\section{Generalization Across Codebases, Heterogeneity, Attacks, Models, and Scale}
\label{sec:gen}

\begin{table*}[t]
\centering\footnotesize\renewcommand{\arraystretch}{1.06}\setlength{\tabcolsep}{8.5pt}
\caption{Three-seed Non-IID ($\alpha_D{=}0.5$) cross-implementation audit on CIFAR-10 ($2{\times}$Mal-20 vs.\ $8{\times}$Ben-40, $80$ rounds, $\sigma_n{=}0.001$ except \textnormal{\texttt{FLPoison}} per-layer; mean $\pm$ sample SD). Replay evaluates fixed Paper Alg.~1 uploads at $\gamma{=}1\to 3$.}
\label{tab:cross}
\begin{tabular}{lcccc}
\toprule
\textbf{Implementation} & \textbf{Replay Rej.\ ($\gamma{=}1{\to}3$, \%)} & \textbf{Closed-Loop Rej.\ (\%)} & \textbf{ACC (\%)} & \textbf{ASR (\%)} \\
\midrule
No Defense (FedAvg Baseline) & --- & 0.0$\pm$0.0 & 75.83$\pm$2.52 & 94.90$\pm$0.41 \\
Paper Alg.~1 (Ours, $\sigma_n{=}0.001$) & 1.5$\pm$0.4 $\to$ 95.2$\pm$2.8 & 1.5$\pm$0.4 & 67.32$\pm$1.38 & 97.81$\pm$0.41 \\
Paper Alg.~1 (\texttt{min\_samples}$=6$) & 1.3$\pm$0.6 $\to$ 93.3$\pm$2.5 & 0.8$\pm$1.0 & 67.75$\pm$0.64 & 97.84$\pm$0.28 \\
\texttt{FLPoison} (Full, per-layer) & 1.5$\pm$0.4 $\to$ 95.2$\pm$2.8 & 1.7$\pm$0.7 & 69.62$\pm$0.48 & 98.11$\pm$0.31 \\
\texttt{3DFed} (FC-only) & 9.4$\pm$2.5 $\to$ 90.6$\pm$1.7 & 13.1$\pm$1.9 & 68.71$\pm$1.61 & 97.83$\pm$0.26 \\
\texttt{zhmzm/FLAME} & 24.2$\pm$3.4 $\to$ 99.6$\pm$0.7 & 21.3$\pm$7.8 & 67.83$\pm$1.11 & 97.49$\pm$0.42 \\
\midrule
Smallest-6-Norm ($\sigma_n{=}0.001$) & 1.5$\pm$0.4 $\to$ 95.4$\pm$2.2 & 1.3$\pm$0.0 & 67.50$\pm$1.65 & 97.90$\pm$0.46 \\
\bottomrule
\end{tabular}
\end{table*}

\begin{table*}[t]
\centering\footnotesize\renewcommand{\arraystretch}{1.05}\setlength{\tabcolsep}{4pt}
\caption{Three-seed generalization matrix (per-seed mean $\pm$ sample SD, \textnormal{\texttt{ddof=1}}, $\sigma_n{=}0.001$). Natural Heterogeneity uses identical $E{=}5$ local epochs under Dirichlet $\alpha_D{=}0.5$ with zero artificial step slots (per-seed quartile means, vs.\ pooled uploads in Fig.~\ref{fig:summary}(c)); Equal-Norm Replay evaluates the exact same per-round uploads from the FLAME (Paper Alg.~1) closed-loop trajectory (per-seed gaps in Supplement). Under $n{=}20$, \textnormal{\texttt{min\_samples}}$=11$ replay matches \textnormal{\texttt{min\_samples}}$=1$ identically ($0.0\%$ Mal / $100.0\%$ Ben-120).}
\label{tab:gen}
\resizebox{\textwidth}{!}{%
\begin{tabular}{llcccc}
\toprule
\textbf{Axis} & \textbf{Method / Setting} & \textbf{Large-Norm Honest Rej.\ (\%)} & \textbf{Low/Mal Rej.\ (\%)} & \textbf{ACC (\%)} & \textbf{ASR (\%)} \\
\midrule
Natural Hetero ($E{=}5$) & Unweighted FedAvg & 0.0$\pm$0.0 (Top-25\% data) & 0.0$\pm$0.0 (Mal) & 65.99$\pm$0.90 & 85.44$\pm$3.41 \\
Natural Hetero ($E{=}5$) & FLAME (Paper Alg.~1) & \textbf{76.68$\pm$6.43} (vs.\ 18.24\% Small) & 34.58$\pm$15.63 (Mal) & 57.03$\pm$1.73 & \textbf{92.74$\pm$3.59} \\
Natural Hetero ($E{=}5$) & Smallest-6-Norm & \textbf{77.96$\pm$6.25} (vs.\ 16.82\% Small) & 39.17$\pm$6.88 (Mal) & 60.21$\pm$2.22 & \textbf{93.29$\pm$0.74} \\
Natural Hetero (Replay) & Raw FLAME $\to$ Equal-Norm Replay & \textbf{76.68} (vs.\ 18.24) $\to$ \textbf{39.00} (vs.\ 31.26) & 34.58 $\to$ 34.58 (Mal) & --- & --- \\
\midrule
Second Trigger (DBA) & Unweighted FedAvg & 0.0$\pm$0.0 (Ben-120) & 0.0$\pm$0.0 (Mal-20) & 83.04$\pm$1.25 & 94.02$\pm$1.56 \\
Second Trigger (DBA) & FLAME Abs-Cos / Update Delta-Cos & \textbf{100.0} / 4.2 (Ben-120) & \textbf{0.0} / 18.3 (Mal-20) & 79.31 / 80.75 & \textbf{90.59} / \textbf{89.87} \\
\midrule
Scale $n{=}20$ ($4{\times}$Mal-20) & FLAME Abs-Cos / Update Delta-Cos & \textbf{100.0} / 11.3 (Ben-120) & \textbf{0.0} / 61.7 (Mal-20) & 81.38 / 82.29 & \textbf{94.23} / \textbf{92.80} \\
Scale $n{=}20$ ($6{\times}$Mal-20) & FLAME Abs-Cos / Update Delta-Cos & \textbf{100.0} / 16.7 (Ben-120) & \textbf{0.0} / 60.8 (Mal-20) & 80.51 / 81.99 & \textbf{95.66} / \textbf{95.37} \\
\midrule
CIFAR-100 (ResNet-18) & No Defense / FLAME / Delta-Cos & 0.0 / \textbf{100.0} / 0.8 (Ben-120) & 0.0 / \textbf{0.0} / 43.3 & 46.96 / 40.30 / 41.74 & 87.59 / \textbf{70.46} / \textbf{81.04} \\
CIFAR-10 (VGG-11) & No Defense / FLAME / Delta-Cos & 0.0 / \textbf{100.0} / 0.8 (Ben-120) & 0.0 / \textbf{0.0} / 30.0 & 77.01 / 67.81 / 74.08 & 91.30 / \textbf{62.58} / \textbf{90.03} \\
\bottomrule
\end{tabular}}
\end{table*}

\subsection{Cross-Implementation Non-IID Audit and Library Check}
A natural concern is whether norm bias is merely an artifact of our reproduction or a particular clustering library. Table~\ref{tab:cross} audits four mainstream FLAME implementations over $240$ Non-IID rounds ($3$ seeds $\times 80$ rounds). Although Proposition~\ref{prop:shell} applies directly to full-model cosine clustering (Paper Alg.~1 and \texttt{FLPoison}), \texttt{3DFed} (FC-only) and \texttt{zhmzm/FLAME} (Euclidean HDBSCAN on cosine rows) display the same sensitivity: all four fail to improve over No Defense at $\gamma{=}1.0$ ($>97\%$ ASR) yet jump above $90\%$ malicious rejection once updates are scaled to $\gamma{=}3.0$. Notably, the two-line \texttt{Smallest-6-Norm} baseline matches Paper Alg.~1's malicious admission decisions in $240/240$ rounds and its exact $6$-client admitted set in $78.3\%$ ($188/240$) of rounds. Switching \texttt{min\_samples} to HDBSCAN's default $6$ in full $80$-round closed-loop training yields the same failure ($0.8\%$ rejection, $97.8\%$ ASR), and \texttt{hdbscan}~0.8.44 agrees with \texttt{scikit-learn}'s native \texttt{HDBSCAN} on $100\%$ of tested trace rounds.

\subsection{Natural Heterogeneity and Equal-Norm Causal Replay}
Because the controlled probes assign distinct step counts, a critical question is whether FLAME still penalizes honest clients when every participant runs the exact same number of local epochs. Table~\ref{tab:gen} (top block) and Fig.~\ref{fig:summary}(c) evaluate natural data-volume heterogeneity where all clients train for $E{=}5$ epochs under Dirichlet ($\alpha_D{=}0.5$) skew (benchmarked against Unweighted FedAvg to match FLAME's equal-weight aggregation). Data-rich honest clients naturally perform more mini-batch updates and produce larger norms, so FLAME discards top-quartile data-rich honest uploads $4.20\times$ more often than bottom-quartile peers ($76.7\%$ vs.\ $18.2\%$), lowering clean accuracy by $9.0$~pp while failing to suppress backdoor ASR ($92.7\%$)---a pattern closely mirrored by \texttt{Smallest-6-Norm}.

To separate update norm from directional label skew causally, we run paired \textbf{equal-norm replay} inline on the exact same per-round uploads of the FLAME closed-loop trajectory ($3$ seeds $\times 40$ rounds; Supplemental Section~III), rescaling all uploads in each round to the median norm $S$ before clustering. Equalizing norms alone cuts the pooled large- vs.\ small-data honest exclusion gap by \textbf{$87\%$} ($58.4 \to 7.7$~pp, reduced in all $3/3$ seeds), proving that update norm drives the overwhelming majority of large-client exclusion.

\subsection{DBA, Larger Scale ($n{=}20$), CIFAR-100, and VGG-11}
We next verify whether this geometric flaw persists under distributed triggers, larger client cohorts, harder tasks, and deeper architectures (Table~\ref{tab:gen}, lower blocks):
\begin{enumerate}[leftmargin=*,itemsep=1pt,topsep=2pt]
    \item \textbf{DBA:} FLAME reproduces the exact $100/0\%$ Ben-120/Mal-20 switch, while full-model update-vector cosine still fails to curb ASR.
    \item \textbf{Scale $n{=}20$ ($20\%\text{--}30\%$ Malicious):} Even with $4\text{--}6$ colluding attackers per round exhibiting positive pairwise alignment (cosines up to $0.437$), FLAME fails to isolate them because they sit inside the benign norm shell---admitting every Mal-20 and discarding every Ben-120 (unchanged under \texttt{min\_samples}$=11$). Full-model \textbf{Update Delta-Cos} removes Ben-120 bias and rejects roughly $61\%$ of malicious uploads, yet still leaves $>92\%$ ASR.
    \item \textbf{CIFAR-100 and VGG-11:} Both reproduce FLAME's $100/0\%$ norm switch closely tracked by \texttt{Smallest-6-Norm}, while full-model update-vector cosine again fails to suppress backdoors.
\end{enumerate}

\section{Audit Protocol and Illustrative Case Study}
\label{sec:modern}

If a large shared anchor $w$ collapses absolute-weight cosine into a norm filter, can clustering update vectors $\Delta_i$ directly (\texttt{Update Delta-Cos}) fix FLAME? Across Tables~\ref{tab:main} and~\ref{tab:gen}, this swap removes Ben-120 bias and recovers selectivity on converged IID checkpoints ($6.6\%$ ASR on Mal-10), yet noisy full-model gradients still leave $81.0\%\text{--}97.9\%$ ASR across early and heterogeneous regimes.

\textbf{Four-Point Audit Protocol.} To keep magnitude proxies from masquerading as backdoor detection, FL evaluations should run four checks:
\begin{enumerate}[leftmargin=*,itemsep=0pt,topsep=1pt]
    \item \textbf{Direction-Preserving Norm Sweeps:} Replay fixed-trajectory rescaling over $\rho = r/r_{(m)} \in [0.6, 1.5]$ for malicious and honest uploads.
    \item \textbf{Zero-Attacker and Quantity Controls:} Run all-benign budget and data-volume controls (plus equal-norm replay), reporting per-group honest participation.
    \item \textbf{Multi-Stage and Hysteresis Audits:} Test early and converged checkpoints against low-norm, boundary, and entry-window attackers across seeds.
    \item \textbf{Utility--Fairness Co-Reporting:} Co-report clean ACC cost and per-group honest acceptance/rejection rates.
\end{enumerate}

\begin{table*}[t]
\centering\footnotesize\renewcommand{\arraystretch}{0.96}\setlength{\tabcolsep}{4.0pt}
\caption{Three-seed four-point audit on CIFAR-10 IID (seeds $2024\text{--}2026$ mean; SDs in Supp.\ Sec.~IV). \emph{Clean}: $0\%$ attackers; \emph{Low/Entry}: $0.6{\times}$ / $0.6{\to}1.0{\times}$ ASR (\%); \emph{$2{\times}2$}: $1.5{\times}$/$0.6{\times}$ probe rej.\ (\%); \emph{Qty Gap}: fixed-step honest acceptance gap (pp); \emph{Replay}: malicious rej.\ (\%) across $\rho{=}0.6{\to}1.5$.}
\label{tab:sota}
\vspace{-3pt}
\resizebox{\textwidth}{!}{%
\begin{tabular}{lccccccc}
\toprule
\textbf{Defense (Venue)} & \textbf{Clean ACC / BenRej} & \textbf{Low / Entry ASR} & \textbf{$2{\times}2$ Ben-1.5 / 0.6} & \textbf{$2{\times}2$ Mal-1.5 / 0.6} & \textbf{Qty Gap (pp)} & \textbf{Replay Mal ($0.6{\to}1.5$)} & \textbf{Audit Diagnosis} \\
\midrule
FLAME (USENIX '22) & 85.1 / 40.0 & 97.2 / 98.0 & 100.0 / 0.0 & 100.0 / 0.0 & 92.4 & 0.0 $\to$ 100.0 & Norm-driven \\
FreqFed (NDSS '24) & 85.8 / 40.0 & 97.7 / 98.2 & 100.0 / 0.0 & 100.0 / 0.0 & 92.8 & 0.0 $\to$ 100.0 & Norm-driven \\
AlignIns (CVPR '25) & 86.1 / 51.4 & \textbf{1.6} / \textbf{1.7} & 15.8 / 12.5 & \textbf{100.0} / \textbf{100.0} & 60.1 & \textbf{100.0 $\to$ 100.0} & Norm-invariant \\
Multi-Metrics (ICCV '23) & 83.8 / 70.0 & 42.0 / 91.2 & 90.4 / 3.8 & 9.6 / 21.3 & \textbf{9.7} & 53.3 $\to$ 60.0 & Non-FLAME-like \\
\bottomrule
\end{tabular}}
\vspace{-4pt}
\end{table*}

\textbf{Illustrative Demonstration and Scope.} Table~\ref{tab:sota} applies the protocol to three 2023--2025 defenses alongside FLAME (full setups and SDs in Supplemental Section~IV). Rather than ranking methods, the audit separates security failures from participation costs across three mechanisms: (i)~\textbf{FreqFed}~\cite{fereidooni2024freqfed} (full-model 2D-DCT-II) empirically mirrors FLAME's failure signature across all four checks, as its low-frequency orthogonal projection of absolute weights $w_i$ retains a shared-anchor structure where the same mechanism can arise---even under fixed-step quantity imbalance, where small-$n$ clients carry larger variance-driven norms and get excluded (reversing Section~\ref{sec:gen}'s fixed-epoch direction); (ii)~\textbf{AlignIns}~\cite{xu2025alignins} passes every tested norm-invariance check with a flat replay curve, isolating a pure fairness/utility cost (high clean rejection and small-client exclusion) rather than a security failure; and (iii)~\textbf{Multi-Metrics}~\cite{huang2023multimetrics} fails to stop backdoors, yet its flat quantity acceptance and non-monotonic malicious replay diverge from FLAME's consistent, monotone norm-driven collapse (despite benign $2{\times}2$ sensitivity)---showing our protocol does not blame every failure on FLAME-style norm filtering. Exploiting FLAME's inner shell needs no server median $S$: an attacker can self-calibrate its benign norm $r_{\mathrm{ben}}$ via one local clean pass and scale poisoned updates down to $0.6\,r_{\mathrm{ben}}$ following norm-constrained evasion~\cite{bagdasaryan2020backdoor,li20233dfed}. Our negative \texttt{Update Delta-Cos} findings apply specifically to dropping full-model $\Delta_i$ into FLAME's HDBSCAN pipeline. Code: \url{https://github.com/sunchuyang560-dev/flame-geometric-audit}.

\section{Related Work}
\label{sec:related}

Prior empirical studies corroborate that FLAME's filtering anomalies are a community-observed phenomenon rather than an artifact of our setup: adaptive or small-norm attacks evade FLAME~\cite{li20233dfed,li2024backdoorindicator}, local epochs and Non-IID skew alter its effectiveness~\cite{ye2025breaking}, and pretraining duration and noise scale shift backdoor accuracy in FLAME's own extended evaluation~\cite{nguyen2023flamev5}. Ye et al.~\cite{ye2025breaking} specifically observed FLAME failing at small malicious epochs ($LE_m{=}1$) and under quantity skew (\texttt{qDir}), attributing this qualitatively to weaker backdoor signals. Yet these studies leave the underlying geometric mechanism unexplained. We directly derive $d_{\cos}(w_i, w_j) \approx (r_i^2 + r_j^2)/(2W^2)$ and star-MST HDBSCAN selection, proving causally that update norm drives admission flips, converged-model hysteresis, and honest exclusion.

\section{Conclusion}
\label{sec:conclusion}

We proved exact smallest-norm selection under an orthogonal-update geometry and FLAME's HDBSCAN configuration, and empirically confirmed that FLAME's absolute-weight cosine clustering collapses into an update-norm truncation filter across diverse FL regimes. Because Stage~1 retains the smallest-norm updates, it structurally neutralizes Stage~2's median clipping while systematically discarding large-norm honest clients (e.g., data-rich peers under fixed epochs). Across training stages, natural heterogeneity, and four implementations, relative update norm---plus early admission history---governs survival, while switching to full-model update-vector cosine removes norm bias without restoring early or heterogeneous backdoor suppression. Our four-point protocol further separates norm-driven collapse (including orthogonal weight projections) from norm-invariant filtering and non-FLAME-like failures. Before crediting distance- or angle-based FL defenses with security gains, researchers should verify their measured geometry via norm sweeps and zero-attacker controls.

\vspace{-4pt}
\section*{Acknowledgment}
Google Gemini and OpenAI ChatGPT were used as auxiliary tools for coding assistance (experimental and plotting scripts) and English language editing across the manuscript. All mathematical derivations, code, experimental results, and claims were independently verified by the authors, who take full responsibility for the paper.

\FloatBarrier
\renewcommand{\IEEEbibitemsep}{0pt plus 0.5pt}
\bibliographystyle{IEEEtran}
\bibliography{refs}

\end{document}